# Flat optics-enabled miniaturized direct laser writing for sub-200 nm nanofabrication

Shubham Meena[1], U Abinash Patro[1], Sanshrey Keshri[1], Santanu Mandal[1], Aravind Yelashetty[1], Junyeob Song[2], Wenqi Zhu[2], Amit Agrawal[3], Tapajyoti Das Gupta[1]*

shubhammeena@iisc.ac.in, u.abinashpatro18@gmail.com, sanshreyk@iisc.ac.in, santanum@iisc.ac.in, aravind@phaseshift.tech, junyeob.song@nist.gov, wenqi.zhu@nist.gov, aka59@cam.ac.uk, tapajyoti@iisc.ac.in

1 Department of Instrumentation and Applied Physics, Indian Institute of Science, Bengaluru, Karnataka, 560012, India
2 Physical Measurement Laboratory, National Institute of Standards and Technology, Gaithersburg, Maryland, 20899, United States of America
3Department of Electrical Engineering, University of Cambridge, Cambridge, CB2 1TN, United Kingdom.
*Corresponding author: tapajyoti@iisc.ac.in ,+918710088334

**Abstract**: Direct laser writing (DLW) typically relies on bulky refractive optics and complex laser architectures for sub-wavelength patterning, limiting the miniaturization and portability of high-resolution nanofabrication systems. Alternatively, planar flat optics offer compact, aberration-corrected wavefront control and have the potential to fundamentally replace these complex optical assemblies while preserving high-resolution nanofabrication. Thus far, however, existing flat-optics-enabled laser writing approaches have largely relied on bulky femtosecond laser sources, metalens arrays, or have been restricted to microscale writing fields, limiting their simplicity, scalability, and practical applicability. Here, we demonstrate a metalens-enabled single-photon-based miniaturized DLW platform in which a dielectric metalens (NA 0.707) paired with a 405 nm laser diode yields a compact lithography platform with a total optical footprint of only $9 \times 9$ $cm^2$, while delivering subwavelength-dimension patterning with feature sizes down to 185 nm and a minimum gap of 192 nm between written structures. The platform also enables the fabrication of high-aspect-ratio structures with aspect ratios up to 1:9, while maintaining uniform patterning over millimeter-scale areas. To demonstrate its versatility, the platform is used to fabricate a diverse range of polymer micro- and nanostructures, including metasurfaces, diffraction gratings, diffractive optical elements, high-aspect-ratio structures, and micro-ring resonator structures with sub-200 nm coupling gaps. Beyond enabling system miniaturization, this work establishes flat optics as a practical optical architecture for subwavelength single-photon laser nanomanufacturing, providing a pathway towards a compact, programmable, and portable fabrication tool for rapid prototyping of micro- and nano-photonic, microfluidic, biosensing, and other structures.

**Keywords:** Metalens, Optical lithography, Miniaturized Direct laser writing, single-photon lithography, polymer nanophotonics, Metasurface

The ability to rapidly prototype complex micro- and nanostructures is central to emerging photonic, micro-optical, and integrated-device technologies. To fabricate such arbitrary shapes without a physical mask, projection lithography uses spatial light modulators (SLM) or digital micromirror devices (DMD) to shape the incident beam into a desired pattern, thereby enabling rapid, maskless, and reconfigurable photopolymerization of complex microstructures by spatially controlling the light pattern[1–4]. However, their resolution is limited by the pixel pitch of the modulator, which is typically several microns, and demands bulky multi-lens and high-NA objectives to achieve sub-micron resolution.

In contrast, direct laser writing (DLW)[5–8] provides a particularly versatile approach by combining maskless exposure with digitally programmable pattern generation, enabling the fabrication of arbitrary three-dimensional geometries. To deliver sub-micron-resolution patterning, DLW still relies on complex, multi-element refractive optical architectures and bulky laser sources, which prevents high-resolution DLW from being realized as a compact and portable fabrication tool.

Apart from miniaturization constraints, conventional DLW also suffers in terms of patterning resolution. This arises from the dependence on conventional high-NA microscopy objectives[9,10] which focus the light beam onto the photoresist for patterning. Such multi-element, high-NA objectives consist of numerous precision-engineered refractive elements designed to compensate for various optical aberrations over a broad wavelength range. Although they provide excellent optical performance, fabrication and alignment tolerances across multiple lenses, together with a broadband design that sacrifices optimal performance at the required lithography exposure wavelength, can broaden the focal spot and degrade patterning resolution.

Emerging advances in metasurfaces[11–17] have introduced flat optics capable of engineering optical wavefronts through subwavelength nanostructures. Unlike conventional refractive optics, which accumulate phase through propagation within multiple curved elements, metalenses generate arbitrary phase profiles within an ultrathin interface. This enables diffraction-limited focusing at high numerical apertures[18,19], in compact form factors, and intrinsic aberration correction[20,21], making flat optics an attractive candidate for next-generation miniaturized lithography systems.

Building on these advantages, recent efforts have explored integrating metalenses into direct laser writing, with initial demonstrations primarily focused on two-photon polymerization (2PP)[22–25]**.** Integrating a metalens in a 2PP-based DLW provides aberration-free, diffraction-limited performance at high NA in a compact form factor, enabling nanoscale fabrication[26]. However, to overcome the inherent low throughput of 2PP, these systems rely on a metalens array and a spatial light modulator for beam shaping[27], resulting in complex, bulky optical architectures and demanding large-scale metalens fabrication.

In contrast to 2PP-based DLW, the application of metalenses in single-photon direct laser writing[28–30] remains relatively limited. Owing to its linear photopolymerization mechanism, single-photon direct laser writing offers substantially simpler optical implementation than 2PP, making it particularly attractive for rapid large-area fabrication of planar micro and nanophotonic devices. Recent studies have demonstrated metalens-based single-photon lithography systems[31]. Notably, these systems depend on supercritical lens design[32] to achieve a sub-micron focal spot. Although supercritical metalens can provide high resolution, but drastically reduce focusing efficiency and enhance sidelobes[33], resulting in low power concentration in the focal spot and pronounced sidelobe intensity, which can induce undesired polymerization around the intended features, primarily deform the fabricated structures, and constrain the writing area to micrometers[34], thereby restricting their applicability to the fabrication of practical high resolution nanophotonic devices[35].

An alternative approach for reducing critical dimension in fabrication is to scale down the exposure wavelength, while a recent study[36] used a high-NA metalens in the deep-UV regime (266 nm) to achieve high-resolution patterning. However, transitioning to deep-UV introduces several system overheads, including a costly deep-UV source and specialized UV-grade optics. Additionally, high-NA metalenses at shorter working wavelengths demand increasingly narrow nanoscale edge-to-edge distances between adjacent meta-atoms, necessitating stringent electron-beam nanofabrication.

Here, we demonstrate a metalens-enabled miniaturized direct laser writing (MDLW) platform that combines single-photon polymerization with high-NA flat optics, thereby addressing both the optical complexity of conventional two-photon polymerization (2PP), deep-UV systems, and the limited performance of single-photon metalens-based DLW approaches. The MDLW platform integrates a dielectric metalens (NA = 0.707) with a compact 405-nm laser diode, confining the whole optical architecture to a $9 \times 9$ $cm^2$ footprint, comparable in scale to a single commercial microscopy objective (~5 cm). This compact lithography system delivers sub-200 nm fabrication with a minimum feature size of 185 nm and a minimum gap of 192 nm between written structures. Beyond sub-wavelength-scale patterning, the system also produces high-aspect-ratio structures with ratios up to 1:9 and maintains uniform patterning over millimeter-scale areas. MDLW enables the fabrication of diverse polymer-based micro- and nano-structures, including diffraction gratings, dielectric metasurfaces, diffractive optical elements, waveguides, and micro-ring resonator structures. These demonstrations establish flat optics as a practical optical architecture for compact optical lithography.

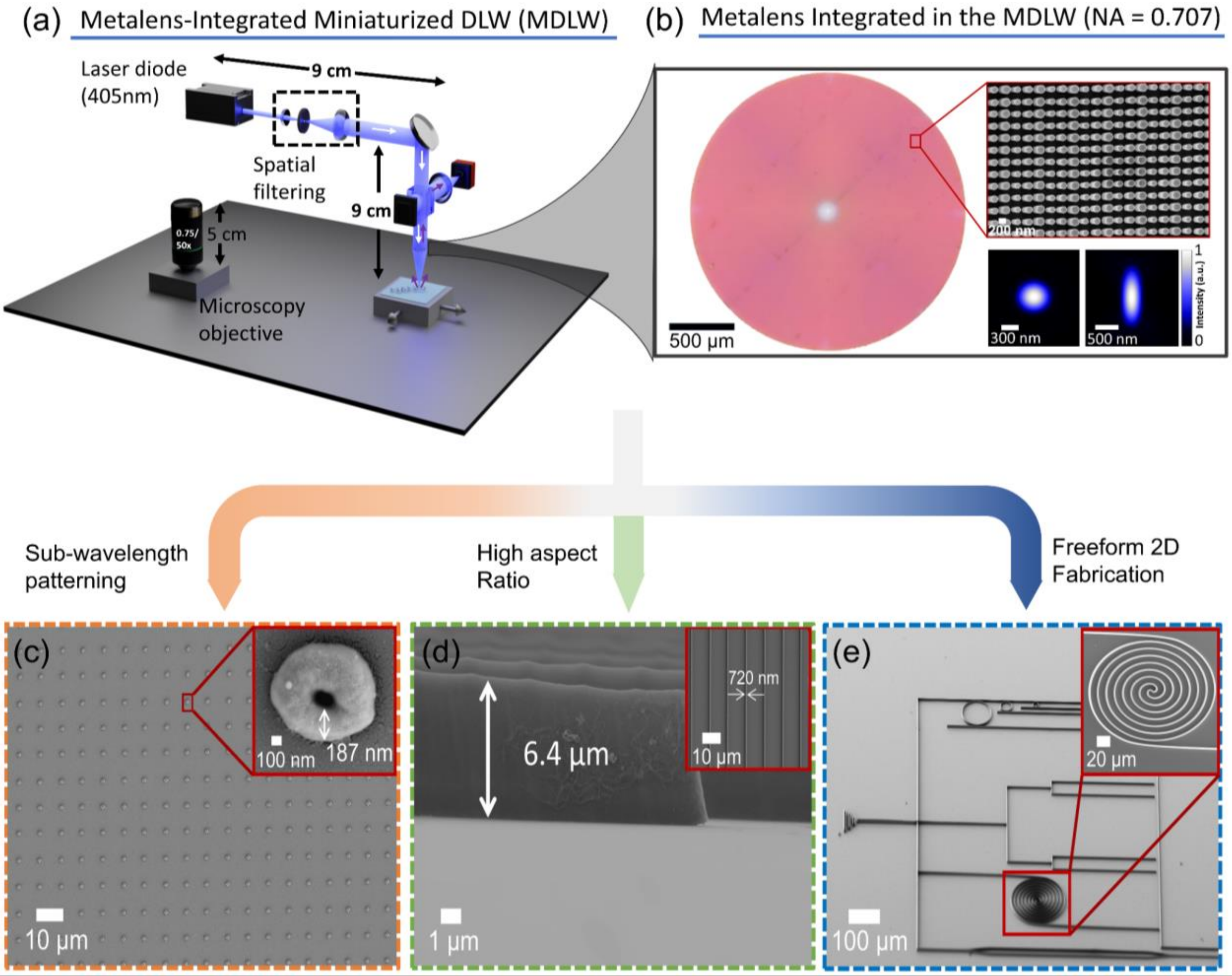

Figure 1: (a) Miniaturized MDLW platform with a $9 \times 9$ $cm^2$ footprint, compared with the ~5 cm length of a conventional 50×, NA 0.75 microscope objective, (b) Bright field microscopy image of 2mm diameter metalens , zoomed scanning electron microscopy (SEM) image of fabricated metalens, simulation results of intensity profile at focal plane and depth of focus, (c) SEM image of donut shaped periodic structures fabricated on SU-8 6000.5, inset shows magnified image of fabricated donut structures having ring width of 187 nm, (d) Cross-sectional SEM image of a high-aspect-ratio grating (height 6.4 µm); inset: top-view SEM image showing a linewidth of 720 nm (aspect ratio ~1:9), (e) SEM image of photonic integrated circuit layout structure fabricated over a millimetre scale area.

**Metalens Integrated Miniaturized Direct Laser Writing (MDLW):** The proposed MDLW platform (Fig. 1a) employs a high-numerical-aperture (NA = 0.707) dielectric metalens designed to operate at 405 nm. Metalens nanopillar array is realized in $TiO_2$, leveraging its strong refractive-index contrast with $SiO_2$ and minimal absorption across the near-ultraviolet spectral region. (Supplementary information S1 Fig. S1a). To establish the design methodology, a 40 μm diameter metalens was first optimized using the Finite-Difference Time-Domain (FDTD) solver in Ansys Lumerical. Diffraction-limited, spherical-aberration-free on axis focusing at high NA was achieved in simulation by implementing an ideal hyperbolic phase profile[37,38]

$$\phi(r) = \frac{2\pi}{\lambda}\left(f - \sqrt{r^2 + f^2}\right) \tag{1}$$

To ensure polarization insensitivity, we used cylindrical-shaped nanopillars as the unit cell. A systematic unit-cell parameter sweep shows that, at a nanopillar height of 550 nm and a period of 190 nm, varying the pillar diameter from 60 nm to 130 nm provides full 0–2π phase coverage with more than 80% transmission (Supplementary information S1). This phase library was subsequently mapped to the target hyperbolic phase function to construct the complete metalens.

Simulation results predict diffraction-limited focusing with a focal-spot full width at half maximum (FWHM) of 296 nm, achieving a focusing efficiency of nearly 65% with negligible sidelobes, which closely matches the diffraction limit of 294nm ($0.514\frac{\lambda}{NA}$). Experimental characterization shows a focal-spot FWHM of approximately 317 nm and a measured focusing efficiency[39] exceeding 52%. The discrepancy is attributed to fabrication imperfections, namely the collapse of high-aspect-ratio pillars during fabrication, the presence of residual electron-beam resist, and the meta atom having a sidewall angle, which results in a tapered shape rather than an ideal cylindrical geometry. (Metalens fabrication and characterization setup discussed in Supplementary Information S2 and fabrication issues discussed in S8).

After confirming diffraction-limited focusing for a 40 μm-diameter aperture in FDTD, the hyperbolic phase profile was analytically recalculated for a 2 mm-diameter aperture at constant NA (0.707, f = 1 mm) and mapped using the same unit-cell library. The final fabricated metalens, with a diameter of 2 mm, within the MDLW platform is illustrated in Fig. 1b. Unlike conventional lithography systems that rely on bulky, high-power, collimated laser sources, the proposed platform employs a compact 405 nm laser diode, enabling a miniaturized, cost-effective nanofabrication platform. Since laser diodes inherently emit a divergent beam with non-uniform spatial characteristics, the emitted beam is conditioned using a spatial-filtering-based 4f optical system (The working principle of the spatial-filtering system is discussed in Supplementary Information S3). This configuration performs beam cleaning, expansion, and collimation to generate a high-quality, collimated beam with a nearly uniform intensity profile across the metalens aperture. Such wavefront conditioning closely replicates the ideal plane-wave excitations, ensuring that the fabricated metalens optical performance closely matches theoretical predictions. Replacing conventional multi-element refractive optics with a compact laser diode and a single metalens architecture reduces the complete optical system to a footprint of only ~9 × 9 $cm^2$ (Experimental MDLW is shown in supplementary information S3), thereby providing a miniaturized high-resolution optical lithography system. Our miniaturized MDLW platform was utilized to fabricate a diverse range of structures with various geometries (discussed in the method section) with feature sizes ranging from subwavelength to several microns (Fig. 1c-e).

**Results and Discussion:** To evaluate the developed MDLW platform, we first compared its capabilities against a conventional microscopy objective (Olympus MPlanFL N 50x/0.75 BDP) -based DLW system (Fig. 2a). For identical illumination conditions, in the case of the microscope objective, the beam was expanded such that it overfills the entrance aperture of the microscope objective, as for the metalens. The intensity profile at the focal plane (Fig. 2b) reveals that the microscopy objective delivered a significantly broader focal spot (FWHM = 420 nm) with more pronounced sidelobes (~9% of peak intensity) than the metalens[40]. The larger focal spot produced by the microscopy objective limits the minimum feature size achievable with DLW, while high-intensity sidelobes cause unwanted exposure of the surrounding region. During high-density patterning, this overexposure leads to feature broadening and merging, thereby limiting the achievable resolution. In contrast, metalens provides a tighter focal spot (FWHM = 317 nm) with substantially lower sidelobe energy (<4% of peak intensity). By delivering sharper focus and mitigating sidelobe interference, MDLW overcomes the optical limitations of conventional DLW and enables the fabrication of high-fidelity nanostructures. (Comparison of fabrication capabilities between conventional microscopy objective-based DLW and MDLW fabrication is discussed in the supplementary information S4).

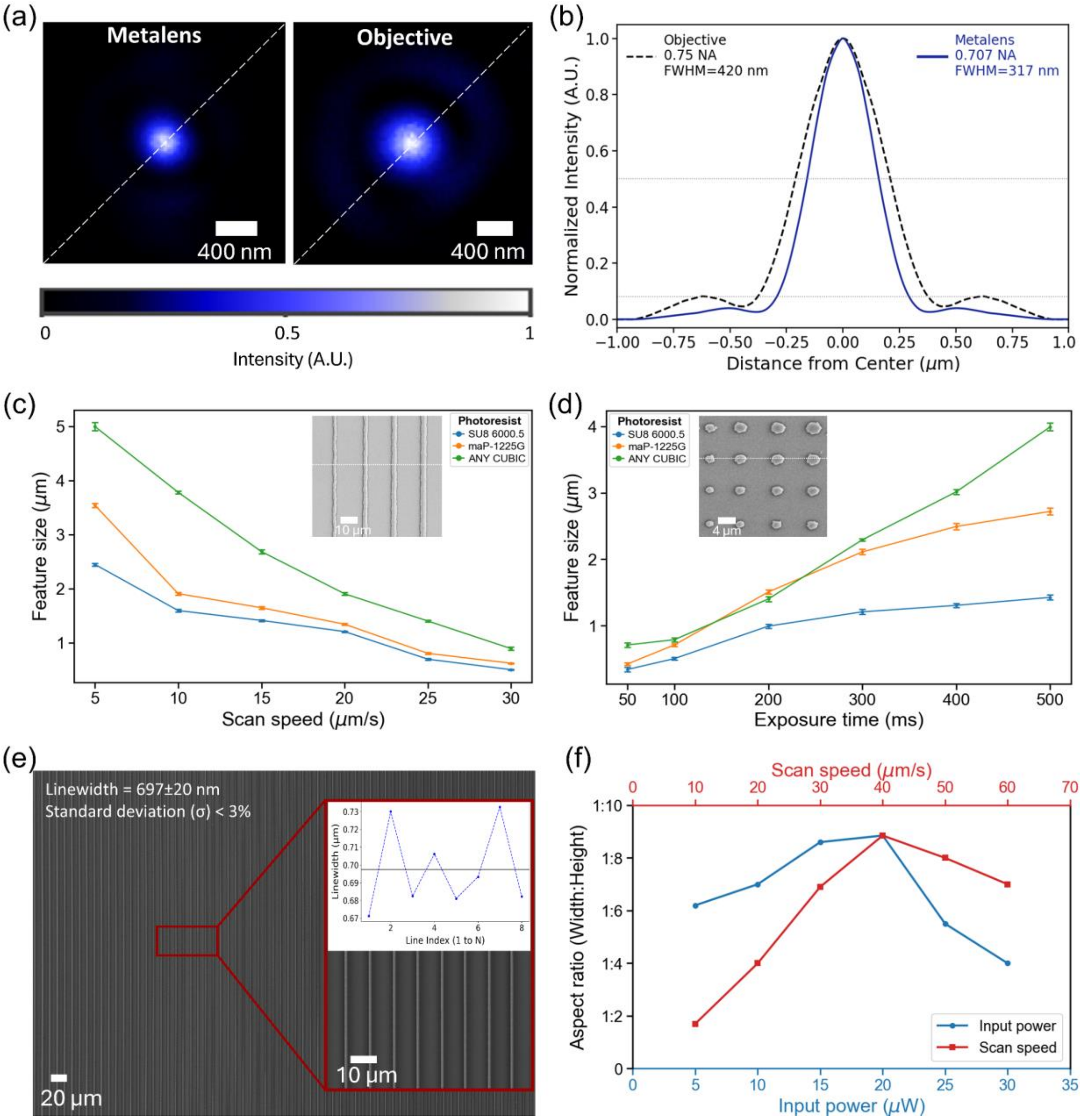

Figure 2:(a) experimentally measured focal spot of metalens (0.707 NA) and microscopy objective (0.75 NA),(b) Intensity profile at the focal plane of metalens and microscopy objective, (c,d) Feature size as a function of scan speed and exposure time for different photoresists at a constant input power of 10 μW. The inset shows structures having different line widths in case of different scan speeds and different diameters of printed dots in case of different exposure times, respectively, fabricated in SU-8 6000.5(e) SEM image of fabricated grating structure by MDLW, Insets show magnified SEM image of the grating lines pattern at the centre of $1mm^2$ area and the line-to-line variation of the measured linewidth (mean 697 ± 20 nm, $\sigma < 3\%$)., (f) Aspect ratio of fabricated structures as function of scan speed at constant input power of 20 μW and as a function of input power at constant scan speed of 40 μm/s.

To establish a process window of MDLW, a detailed investigation of the dependence of fabricated feature dimensions on exposure time and scan speed for different photoresists is shown in Fig. 2c,d. The dependence of feature size on exposure time and scan speed follows the dose-threshold behavior of the photoresist, and the feature width as a function of exposure dose is given as follows[41]:

$$W = \sqrt{2}w\sqrt{\ln\frac{D_0}{D_t}} \tag{2}$$

where $w$ is the beam waist, $D_0$ is the peak exposure dose, $D_t$ is the photoresist threshold dose, and W is the width of the fabricated feature. Increasing the exposure time or decreasing the scan speed increases $D_0$ relative to $D_t$, thereby increasing W.

We used cationic resists (SU-8 6000.5) for high-resolution fabrication, whereas high-aspect-ratio structures were fabricated by exploiting the light-induced self-writing property[42] of free radical-based ANYCUBIC photoresist. The influence of input power and scan speed on the aspect ratio of fabricated structures is shown in Fig. 2f (cross-sectional images of structures with different aspect ratios fabricated with the optimized input power and scan speed, as discussed in supplementary information S5). To evaluate fabrication uniformity over an area, MDLW was used to fabricate a grating pattern on a 1 $mm^2$ area with a constant period (Fig. 2e), a standard test structure in lithography. Line-profile metrics within the marked region (red box in fig. 2e) revealed a mean feature dimension of $697 \pm 20$ nm, corresponding to a standard deviation ($\sigma$) below 3% across the measured line. This minimal dimensional variation confirms high fabrication fidelity provided by MDLW, demonstrating its suitability for large-area periodic micro- and nanostructures.

**Fabrication of Geometrically Versatile Micro and Nanostructures:** Fig. 3 demonstrates the capability of MDLW to fabricate high resolution nano and microstructures with diverse geometric designs.

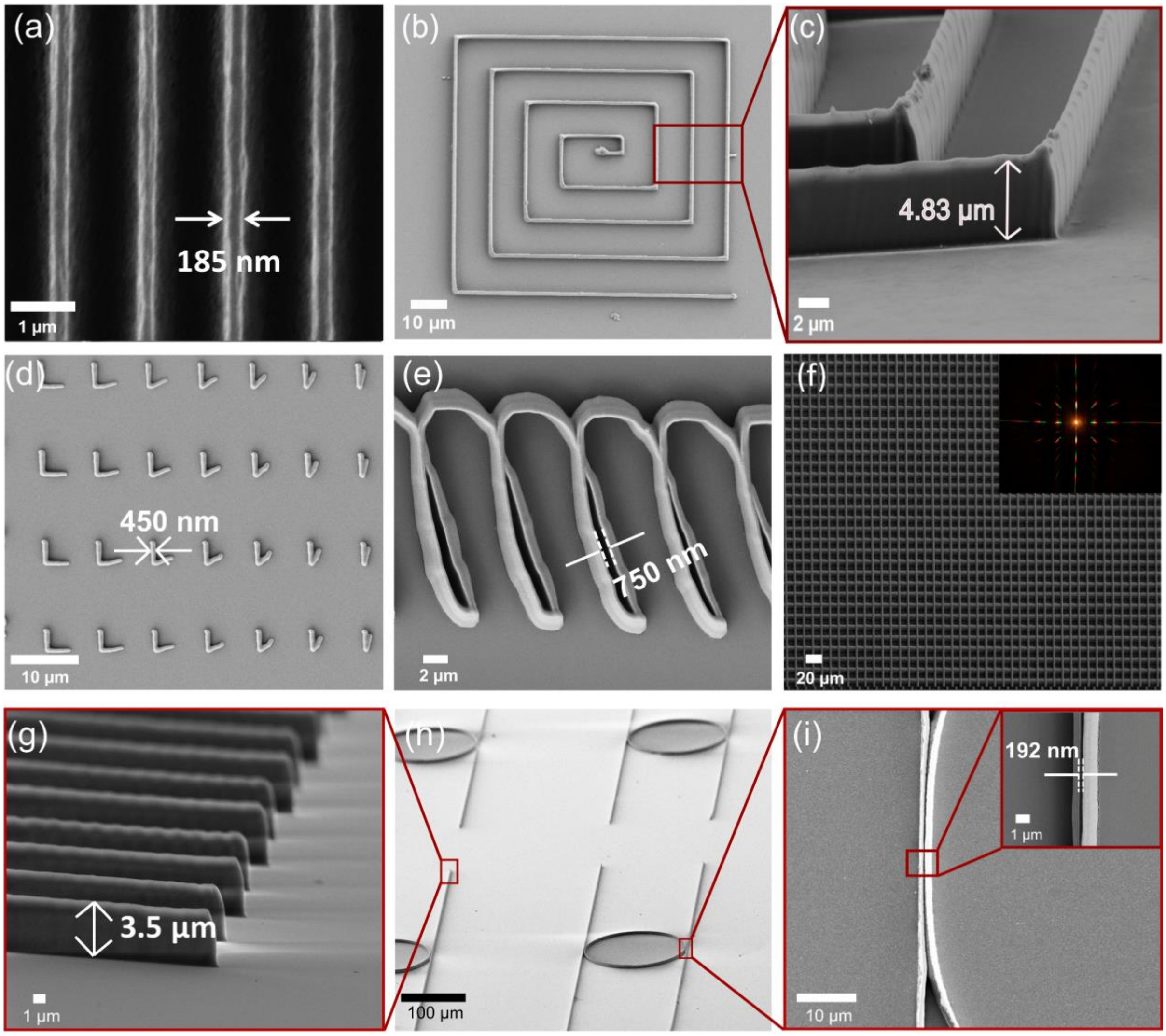

Figure 3: (a) SEM image of a grating with a linewidth of 185 nm, (b) SEM image of square shaped spiral with an aspect ratio of 1:6,(c) cross-sectional SEM view of high aspect ratio spiral structure,(d) SEM image of metasurface made of V-shaped unit cell with minimum dimension of 450 nm,(e) SEM image of a two-dimensional helix-like coil structure, (f) SEM image of a two-dimensional grating. Inset shows the diffraction pattern generated by the grating under white light illumination,(g) Cross-section SEM view of bus waveguide with a height of 3.5 µm; (h) SEM image of a periodic micro-ring resonator fabricated over $2mm^2$ area; (i) magnified SEM image of the micro-ring resonator coupling region, showing the minimum coupling gap of 192 nm.

Under the optimized near-threshold exposure conditions (equation 2), the platform enabled the fabrication of lines with feature dimensions down to 185 nm (Fig. 3a), corresponding to a feature size of nearly $0.457\lambda$, demonstrating the system's ability to achieve subwavelength pattern definition using single-photon polymerization. In addition, high-aspect-ratio[43] fabrication from MDLW is validated by patterning a square spiral with a height of 4.83 µm and a linewidth of 800 nm, yielding an aspect ratio of approximately 1:6 (Fig. 3b). Fig. 3c shows a cross-sectional inspection of the fabricated spiral, revealing smooth sidewalls and uniform profiles, highlighting the system’s proficiency in high-aspect-ratio fabrication.

The MDLW was then used to fabricate various complex geometrical structures, including metasurfaces composed of V-shaped nanoantennas[44] with varied opening angles and helix-like coil structures (Fig. 3d,e). Uniform and well-defined fabrication of complex geometries confirms that the system can accurately fabricate detailed micro- and nanostructures.

**Large-area fabrication:** To demonstrate large-area fabrication fidelity of MDLW, a two-dimensional diffraction grating with submicron features was fabricated over millimeter-scale areas (Fig. 3f). A uniform diffraction pattern under white-light illumination indicates excellent fabrication of dense patterns over a large area.

To further validate large-area scalability, periodic micro-ring resonator[45,46] structures were fabricated over an area exceeding 2 $mm^2$ using a standard ANYCUBIC negative-tone photoresist (Fig. 3h). The bus waveguide and ring resonator have widths of 1.8 μm and heights of 3.5 μm, corresponding to a 1:2 aspect ratio with smooth, nearly vertical sidewalls (Fig. 3g). The bus waveguide has a length of approximately 900 μm, while the resonator diameter is 200 μm. Notably, a minimum coupling gap of approximately 192 nm, equivalent to $0.47\lambda$, was achieved between the ring and bus waveguides (Fig. 3i), demonstrating the MDLW system's ability to precisely define nanoscale separations between written structures, a key requirement for evanescent coupling in integrated photonic devices.

**High-Resolution diffraction grating and metasurface:** Fabrication with subwavelength resolution and precise patterning offered by MDLW was exploited to fabricate high-resolution metasurfaces and gratings with systematically varied periodicity.

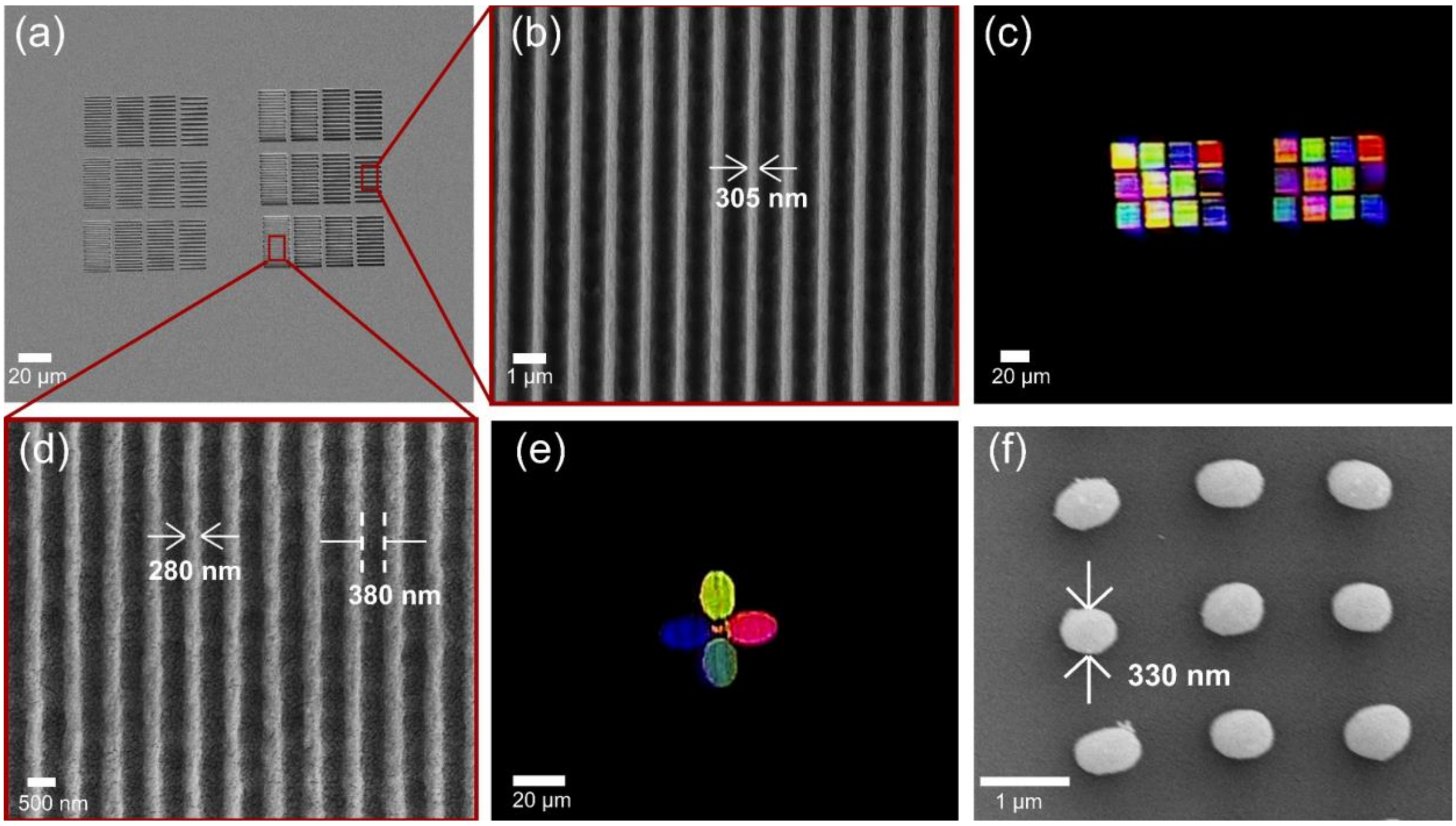

Figure 4:(a) SEM image of grating array with different periodicities, (b) SEM image of grating with linewidth of 305 nm and period of 1 μm,(c) Microscope image observed in dark field mode when the grating arrays are illuminated by a white light source,(d) SEM image of grating with subwavelength linewidth of 280 nm and subwavelength edge to edge distance of 380 nm ,(e) Microscopy image of Multi coloured flower pattern,(f) Metasurface with sub wavelength feature size of unit cell 330 nm and 1 μm periodicity.

Grating arrays with dimensions ranging from subwavelength to several micrometers, with each grating size of 20μm×20μm, were fabricated using positive-tone ma-P 1225G photoresist on a glass substrate (Fig. 4a), achieving a minimum linewidth of 280 nm and an edge-to-edge distance of 380 nm for well-resolved fabrication (Fig. 4d). The fabricated grating arrays were imaged with an optical microscope under white-light illumination in dark-field mode using a 20× objective, with the sample viewed normal to the substrate surface(Fig. 4c). The vivid colours of visible spectra are achieved by systematically varying the periodicity of gratings.

We harnessed this tunable coloration property of grating structures to fabricate a multi-coloured flower pattern (Fig. 4e), which highlights the potential of MDLW for programmable structural colour generation and fabrication. Furthermore, metasurfaces with sub-wavelength-scale feature sizes were fabricated in SU-8 6000.5 negative photoresist on glass substrates, with a minimum feature size of 330 nm and a periodicity of nearly 1 µm (Fig. 4f), which have potential applications as refractive-index sensors[47].

**Periodic Functional Diffractive Optical Elements:** To validate precise control over feature dimensions and reproducibility capability of MDLW, functional diffractive optical components were fabricated, and their experimental performance was compared with corresponding simulation results.

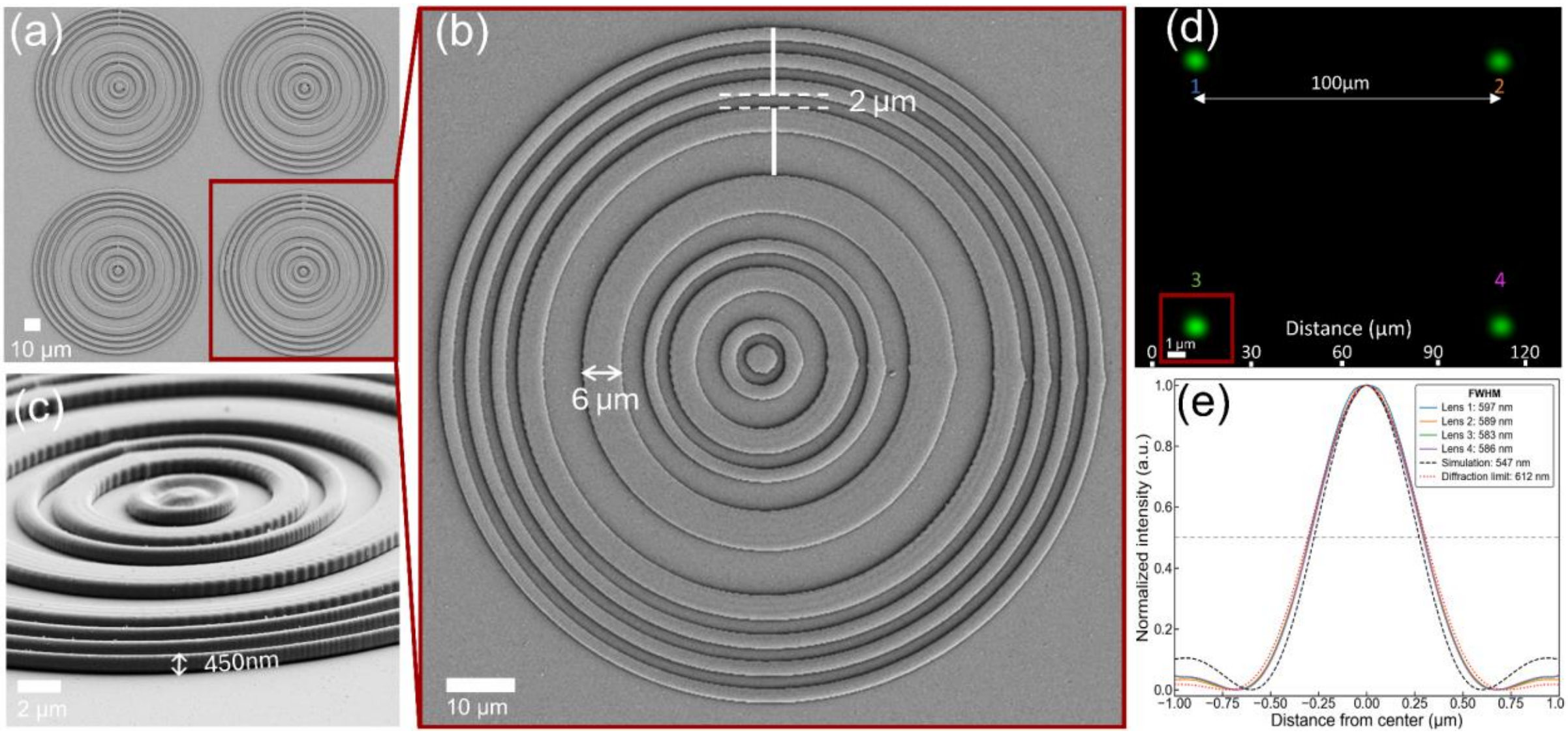

Figure 5: (a) SEM image of a 2×2 array of DOE lenses,(b) Zoomed SEM image of DOE lenses, (c) Tilted SEM view of DOE,(d) Measured focal spots of DOE lens array at 532 nm. The scale bar inside the red box (1 µm) gives the true size of the focal spots. The x-axis and the marked distance (100 µm) are for representation only, indicating the positions of the spots and relative distance between them in the image plane, and are not drawn to scale. (e) Comparison of the experimentally measured intensity profile of all 4 lenses with simulated intensity profiles at the focal plane.

Using SU-8 6000.5[48]we fabricated a 2×2 array of flat lens[49,50] having sub-diffraction focusing ability. Each lens, with a diameter and focal length of 100 µm at a working wavelength of 532 nm, provides an NA of 0.447 (Fig. 5a). The elementary unit of the lens consists of a series of concentric binary phase belts having a width of 2 µm (Fig. 5b) and a constant height (h) of 450 nm, which provides a phase delay of $\pi$ given by

$$\phi = \frac{2\pi h}{\lambda}(n-1) \tag{3}$$

where n is the refractive index (1.59) of SU-8 6000.5 at 532 nm. The binary phase state (0 or $\pi$) of each 2 µm zone was optimized to produce a sub-diffraction focal spot, so that adjacent zones with the same phase merge into rings with widths ranging from 2 µm to 6 µm (the detailed zone design is given in Supplementary Information S6, Table S1)

Optical characterization of all four lenses revealed that experimentally measured focal spots closely align with the simulation results (Fig. 5d,e). The average experimental FWHM of 589

± 8 nm ($0.495\frac{\lambda}{NA}$) is in close agreement with the simulation value of 547 nm ($0.46\frac{\lambda}{NA}$) and remains smaller than the diffraction-limited value of 612 nm ($0.514\frac{\lambda}{NA}$), with lens-to-lens variation ~1%, which highlights the reproducibility capabilities for functional components fabricated by MDLW. As shown in Fig. 5e, the sidelobe intensity in the experimental measurement is lower than the simulation values, consistent with the slightly broader focal spot observed experimentally. As for fixed NA, narrowing the focal spot FWHM below the diffraction limit transfers energy into the sidelobes; as the focal spot broadens from the simulated sub-diffraction width towards the diffraction limit, the sidelobe intensity decreases; however, the largest focal spot FWHM (597 nm) remains sub-diffractive. Such sub-diffractive flat lens arrays could replace refractive micro-lens arrays for imaging and can be used for parallel high-resolution lithography.

A comparative study between the proposed MDLW System and existing metalens-based direct laser writing platforms is presented in Table 1 and Fig. 6 (A detailed quantitative comparison study of MDLW with reported Metalens-based DLW approaches across key DLW Parameters discussed in supplementary information S7).

Table 1: Key DLW Parameters of different Metalens-integrated DLW

| Work | Process / wavelength | Minimum dimension | NA | System requirement | Fabrication area shown |
| --- | --- | --- | --- | --- | --- |
| Hadibrata et al.[26] | 2PP / 780 nm | 220 nm | 0.85 | Inverse-designed metalens, femtosecond laser | 100 $\mu m^2$ |
| Gu et al.[27] | 2PP / 800 nm | 113 nm | 1.0 | 370 × 350 metalens array, ultrafast laser amplifier, SLM | 12 $cm^2$ |
| Peng et al.[31] | DUV / 266 nm | 1.5 µm | 0.184 | Single metalens, ultrafast laser | 100 $\mu m^2$ |
| Fu et al.[34] | Single-photon / 405 nm | 265 nm | 0.45 | Supercritical metalens, 405 nm nanosecond pulsed laser | 25 $\mu m^2$ |
| Abdelraouf et al.[36] | DUV / 266 nm | 100 nm | 0.7 | Single metalens, deep-UV (266 nm) pulsed laser | 10 $\mu m^2$ |
| This work | Single-photon / 405 nm | 185 nm | 0.707 | Single metalens, 405 nm laser diode | > 2 $mm^2$ |

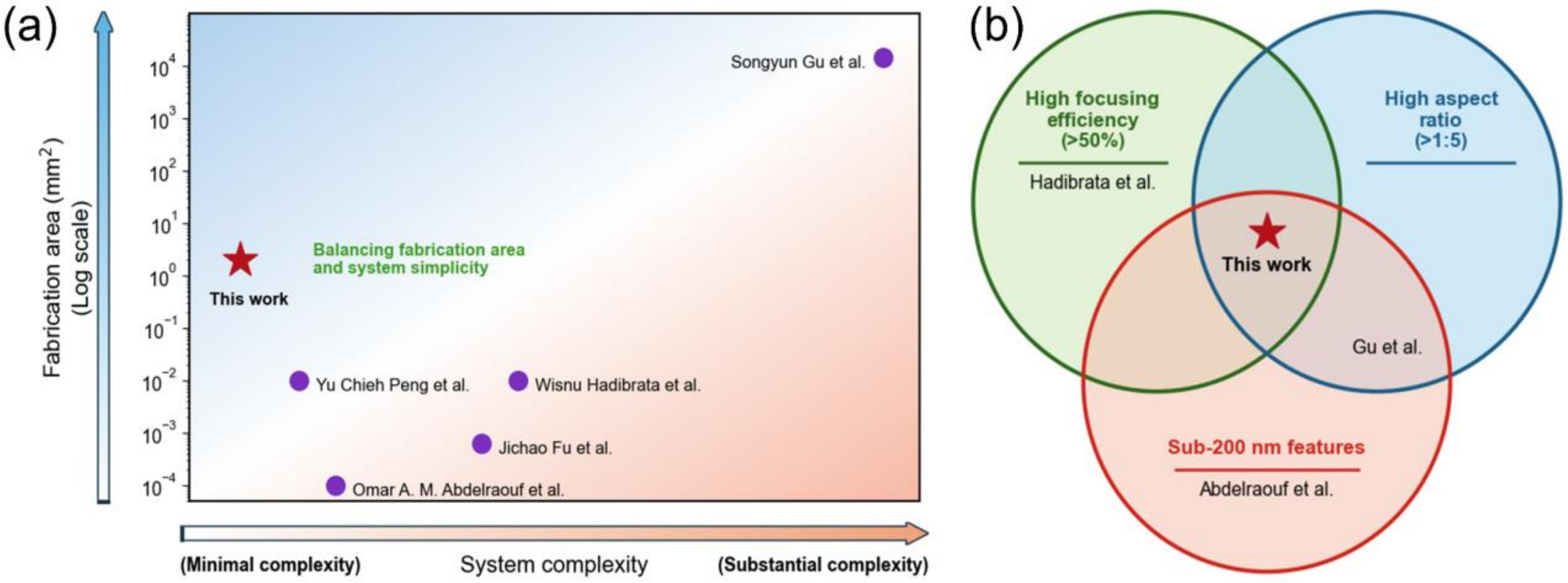

Figure 6: Comparison between MDLW System and existing metalens-integrated DLW. (a) shows a comparison of the trade-off between fabrication area and system complexity; (b) shows multiple fabrication capabilities achieved by the MDLW system.

Fig. 6a compares MDLW with the existing metalens-based DLW systems in terms of system complexity and demonstrated fabrication area. The x-axis represents the complexity for designing the system, which is ranked qualitatively according to the following parameters: the computational cost of designing the metalens; the complexity of the metalens architecture and its fabrication; the type of light source and working wavelength, which affect the system miniaturization and cost ; and the additional components required.

Songyun Gu et al. used a scalable hyperbolic phase but required a 370×350 metalens array and an SLM to overcome the inherent low throughput of 2PP. Although Hadibrata et al. and Fu et al. employed compact single metalenses, they were based on inverse design and supercritical designs, respectively, whose computational cost increases rapidly with aperture size. In lithography, a large aperture is advantageous: it collects a larger fraction of the incident beam, delivering more optical power to the focal plane, and at a fixed NA, the focal length scales with the aperture radius, providing a long working distance that keeps the metalens well separated from photoresist, preventing contamination. Peng et al. and Omar et al. employed deep-UV metalens, which require UV-grade optics; moreover, high-NA deep-UV metalens require very small gaps between adjacent meta-atoms, pushing the limits of electron-beam lithography.

Apart from challenges in metalens architecture, the use of high-power, bulky laser sources in all of these approaches limits system miniaturization.

In contrast, MDLW uses an analytical hyperbolic phase profile that scales directly to large apertures at minimal computational cost, providing a simple metalens architecture, while the compact 405 nm continuous-wave laser diode enables a miniaturized system without specialized optics.

The y-axis represents the demonstrated fabrication area. Except for the metalens array approach of Gu et al., all other systems use sample translation. However, the achievable area depends not only on the motorized stage translation range but also on the metalens and the writing process. The single metalens used in Hadibrata et al. suffers from the inherent low throughput of the 2PP process. The strong sidelobes of the supercritical metalens of Fu et al. cause unwanted exposure that accumulates in large, dense patterns, limiting the patterning area to a few tens of micrometers. The low-NA (0.184) deep-UV of Peng et al. provides a large depth of focus, which reduces sensitivity to substrate flatness for large-area patterning but limits the feature size to ~1.5 µm. Abdelraouf et al. have proposed high-NA deep-UV metalens lithography, demonstrated on test patterns over micrometer-scale areas, which could, in principle, be extended to larger areas by sample translation. MDLW combines sub-micron features, low sidelobes (<4%), and a ~1 mm working distance, enabling uniform patterning over millimeter-scale areas with a simple single-photon system.

Fig. 6b summarizes the key fabrication metrics of the compared systems: focusing efficiency above 50%, aspect ratios above 1:5, and feature sizes below 200 nm. Existing metalens-based DLW systems achieve at most two of these simultaneously: Hadibrata et al. report a high focusing efficiency; Gu et al. achieve high-aspect-ratio structures and sub-200 nm features; and Abdelraouf et al. achieve sub-200 nm features. In contrast, MDLW satisfies all three criteria simultaneously, with a measured focusing efficiency of 52%, aspect ratios up to 1:9, and a minimum feature size of 185 nm, within a compact single-photon platform.

**Conclusion**: In this work, we demonstrate a miniaturized direct laser writing (MDLW) platform by replacing multi-element refractive optics with a single flat optic and bulky laser sources with a compact laser diode. The system achieves sub-wavelength fabrication with feature sizes down to 185 nm, nanoscale separation of 192 nm between adjacent structures, and an aspect ratio up to 1:9, while maintaining large-area patterning capability within an compact optical footprint of $9 \times 9$ $cm^2$. Comparative studies confirm that the developed MDLW system delivers better optical performance by providing tighter focus and lower sidelobes compared to conventional high-NA (0.75 NA) objective-based optical lithography. This performance arises from the metalens’s intrinsic phase-engineering capability, which enables spherical aberration-free, near diffraction-limited focusing at high numerical apertures without the alignment complexity or fabrication challenges associated with refractive optics.

The developed MDLW platform can fabricate a diverse range of polymer-based micro- and nanostructures with potential applications in several fields. High-resolution diffraction gratings enable the generation of structural color, while polymer-based metasurfaces can provide a versatile platform for refractive-index and wavelength sensing. The fabricated diffractive optical elements (DOEs) can be employed for beam shaping, homogeneous illumination, and large-area imaging, offering a lightweight alternative to conventional microlens arrays in compact optical systems. In addition, the successful realization of integrated ring resonator structures with well-defined waveguide geometries and nanoscale coupling gaps indicates the platform's potential for integrated photonic circuits fabrication. Furthermore, the ability to fabricate high-aspect-ratio polymer microstructures broadens the scope of the proposed system, extending the platform to microfluidic channels, master molds for soft lithography, and other complex two-dimensional microsystem architectures.

Beyond performance parity, the MDLW system significantly simplifies the optical architecture and dramatically shrinks the form factor of high-resolution lithography tools, with the complete optical setup confined to an overall size of ~$9 \times 9$ $cm^2$ comparable in scale to a single commercial microscope objective (~5 cm in length).

In terms of instrumentation, MDLW reduces a high-resolution optical lithography tool to the scale of a microscopy objective. This opens opportunities for portable, low-cost, and modular nanofabrication instruments capable of fabricating important optical components, including diffraction gratings, flat lenses, ring resonators, structural color generation, and metasurfaces, which are key building blocks of compact optical instruments such as miniaturized spectrometers, wavefront sensors, and integrated photonic sensors.

Despite these advantages, the current MDLW platform has limitations. The DLW system relies on point-by-point scanning, which results in a trade-off between high speed, large-area writing, and dense patterning. This limitation can be addressed in future work by generating a sidelobe-suppressed optical needle and a single metalens capable of generating multiple focal points on a single plane.

Together, these findings position metalenses as practical elements for next-generation lithography, revealing that a single flat optics can deliver the focusing precision traditionally reserved for complex, multi-lens objectives. By unifying sub-wavelength resolution, large-area coverage, and an compact footprint, our approach addresses long-standing limitations in single-photon-based tabletop nanofabrication.

**Metalens Fabrication Method:** Metalens is fabricated by e-beam lithography. The metalens was fabricated using a damascene process. Following substrate cleaning with acetone and IPA, a positive e-beam resist (ZEP520A) was spin-coated onto the substrate. The pattern was exposed using a JEOL JBX-6300FS e-beam writer operating at 100 kV and subsequently developed. A low-temperature ALD process (Arradiance GEMStar ALD) was then employed to deposit $TiO_2$ uniformly across the substrate. Reactive ion etching(Oxford Instruments Plasmalab 100) was performed to remove the $TiO_2$ film until the underlying e-beam resist was exposed. Finally, the e-beam resist was thoroughly stripped using N-methyl-2-pyrrolidone (Kayaku Remover PG) followed by an IPA rinse., leaving behind the TiO2 meta-atoms on the glass substrate(Figure 1b).The fabricated metalens has a diameter of 2 mm.

**Thin Film Preparation Method for Direct Laser Writing:** Thorlabs glass coverslips (CG15CH) were used as substrates. The substrates were cleaned by sequential sonication in acetone, isopropyl alcohol (IPA), and deionized (DI) water, followed by drying with a nitrogen blow. A photoresist layer was then spin-coated onto the cleaned substrate at a controlled rotation speed to obtain the desired film thickness and subsequently exposed to the focused UV light transmitted through the metalens.

**Characterization of feature size and aspect ratio:** The fabricated structures were characterized by scanning electron microscopy (SEM). The linewidth was measured from the top view, and the height was measured from a cross-sectional SEM image (recorded at a tilt angle and corrected for tilt). All dimensions were extracted using ImageJ, and each reported value is the mean of 5 measurements taken at different positions along the structure ( which has a length of 100 μm). The aspect ratio was then calculated as the ratio of measured linewidth to the measured height.

**Fabrication of Donut-shaped structure:** We placed a Zero-Order Vortex Half-Wave Retarder in front of an incoming collimated beam, which generates a donut-shaped beam that is focused by the metalens onto the photoresist to fabricate a donut-shaped structure (Figure 1c).

**Acknowledgments:** The authors would like to thank the Ministry of Electronics and Information Technology (MeitY) (GG-11/5/2021-R&D-E) for funding and supporting this project. The authors gratefully acknowledge the support received from the MoE Fellowship by the Indian Institute of Science, funded by the Ministry of Education, Government of India. The authors also acknowledge Physical Measurement Laboratory, National Institute of Standards and Technology, Maryland, USA for providing their fabrication facilities and the Micro and Nano Characterization Facility (MNCF), CeNSE, IISc Bengaluru for providing access to their characterization facilities

**Author Contributions:** Shubham Meena contributed to the development of the Characterization setup, the development of the Metalens Integrated DLW system, the optimization of fabrication parameters for different photoresists, and the fabrication of final structures. U Abinash Patro contributed to the simulation of the metalens and development of the Characterization setup; Sanshrey Keshri contributed to hardware and software integration, which is used for optimizing process for complex structure fabrication; Santanu Mandal contributed to the design of the flat lens (DOE), Aravind Yelashetty contributed to the experimental setups; Amit Agrawal, Wenqi Zhu and Junyeob Song contributed to the fabrication of the metalens; Tapajyoti Das Gupta supervised the research project. Tapajyoti Das Gupta and Shubham Meena wrote the manuscript. All authors gave consent for the manuscript.

**Data availability:** All data supporting the findings of this study are provided in the article and its Supplementary Information. Additional data related to this paper are available from the corresponding authors upon request.

**Conflict of Interest:** All authors gave consent for the manuscript. The authors declare no competing financial interests

**Supplementary Information:** Additional supporting data, detailed methodology, and supplementary figures are provided in the Supplementary Information.

# Supplementary Information of

## Flat optics-enabled miniaturized direct laser writing for sub-200 nm nanofabrication

**S1: Simulation design of metalens:** Figure S1 shows the simulation result of the metalens. We used the FDTD module in ANSYS Lumerical for the simulation. Unit cell parameter sweep for $TiO_2$ based meta-atoms, shown in Fig. S1(d), indicates that at a constant height of 550nm, a complete $2\pi$ is achieved while maintaining more than 80% transmission. Fig. S1(f) shows that a FWHM of 296 nm is achieved with the designed metalens at an NA of 0.707.

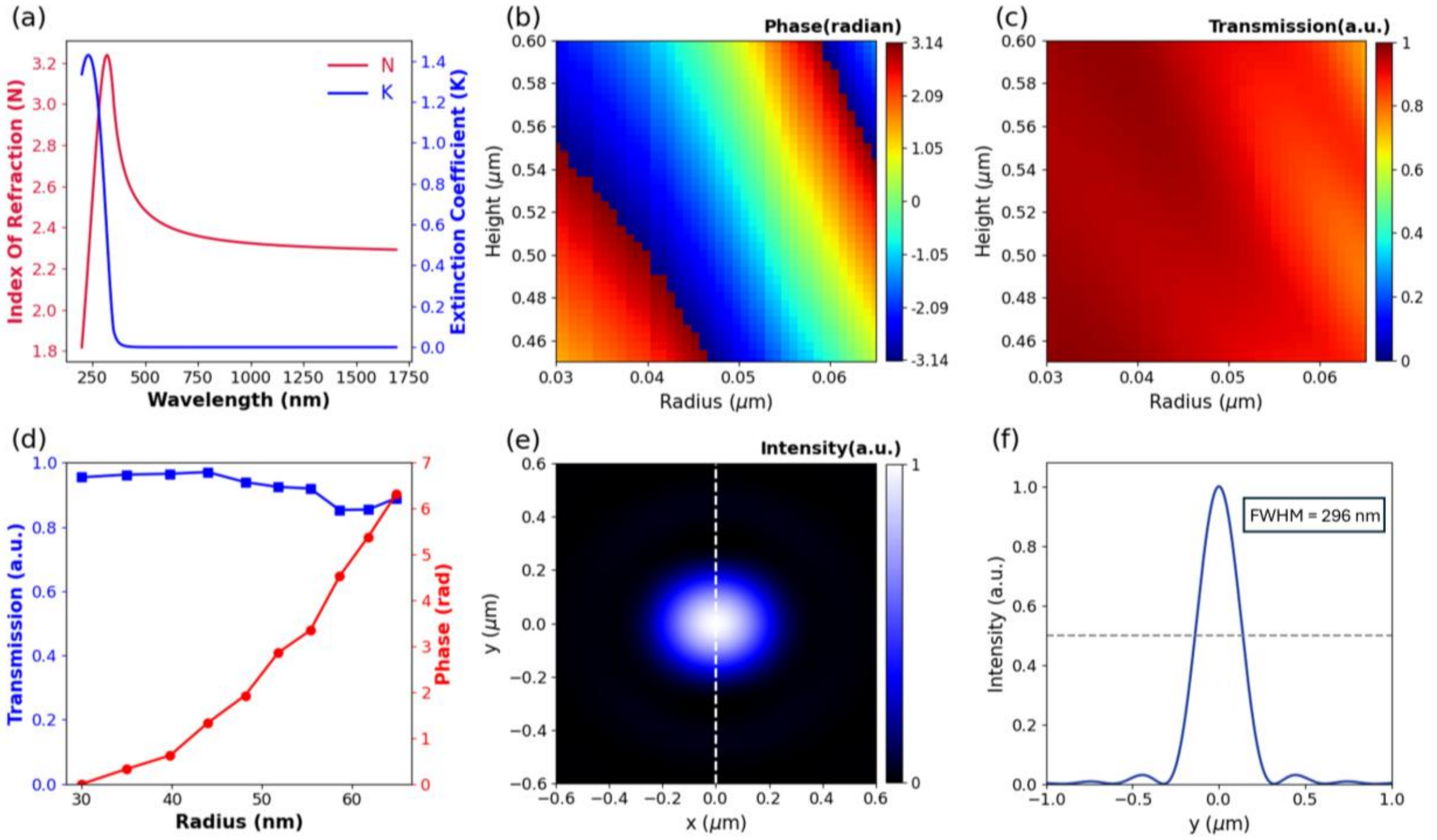

Fig. S1: (a) Wavelength-dependent refractive index (n) and extinction coefficient (k) of $TiO_2$ used in the design of the meta-atoms (b) Heatmap of Phase imparted by cylindrical meta-atom as a function of height and radius, (c) Heatmap of normalized Transmission as a function of height and radius of cylindrical meta-atom (d) Transmission and Phase as a function of radius of unit cell at constant height of 550nm,(e) focal spot of simulated metalens of radius 20μm and NA of 0.707,(f) cross-section view of intensity distribution at focal plane

## S2: Characterization setup of fabricated metalens:

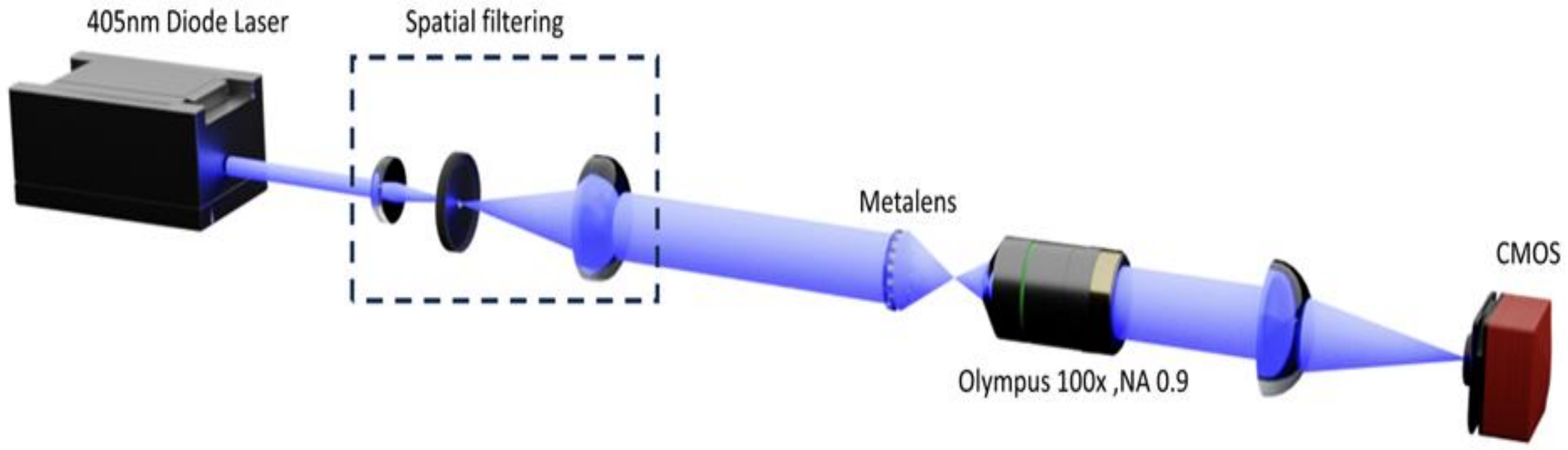

Fig. S2: Schematic diagram of characterization setup

The focal spot of the metalens was characterized using a horizontal brightfield microscope setup, as shown in Fig. S2. A laser diode (Thorlabs LP405C1), working wavelength of 405 nm used as a source. The output from the diode laser was collimated and spatially filtered to get a clean collimated beam with the help of a spatial filtering system. The light incident on the metalens which is held on a 5-axis stage to correct any aberration due to the relative tilt of the metalens with respect to the incident beam and was mounted on a translation stage translating along the optical axis is focused on the focal plane of microscopy objective (Olympus 100x, NA 0.9). A plano-convex lens (f=500 mm) used as a tube lens, which focuses the collimated output from objective to CMOS camera (Thorlabs CS126U). The magnification of the microscope setup was characterized using a USAF target.

## S3: Metalens Integrated Miniaturized Direct Laser Writing System (MDLW):

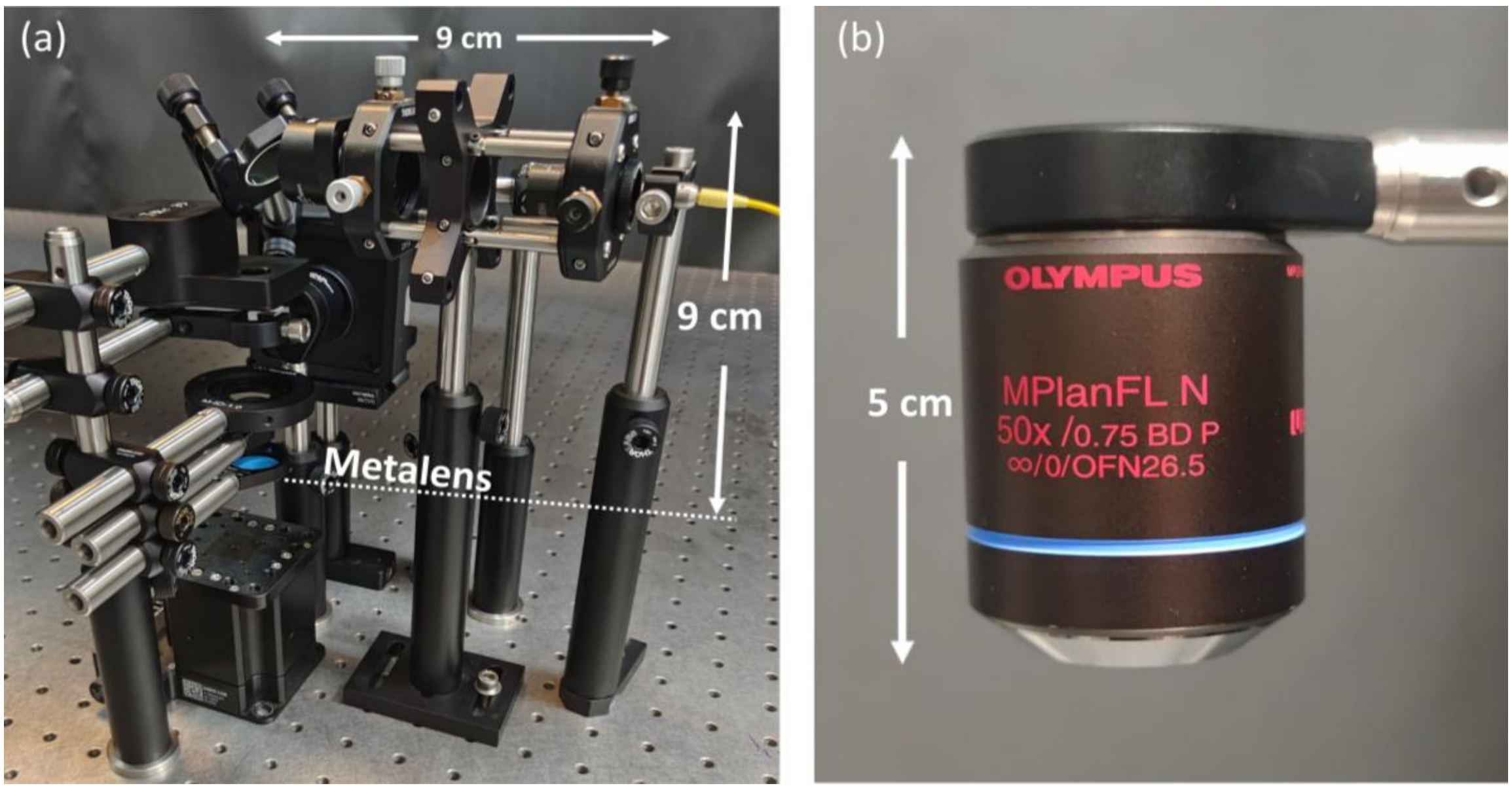

Fig. S3: (a) Metalens-integrated miniaturized DLW system with size of 9cm×9cm, (b) Olympus 50x objective of length 5cm

Figure S3 illustrates the Miniaturized metalens-integrated direct laser writing (MDLW) system, The system combines a 405 nm diode laser with the fabricated metalens (NA = 0.707) on a 500 μm-thick glass substrate. The collimated Gaussian beam is achieved by the spatial filtering system, which consists of a 4f lens system and a pinhole, where the output of the laser diode, which consists of a Gaussian envelope modulated by intensity ripples, is focused to the center of the pinhole, which is placed at the back focal plane of an aspheric lens ($f_1$ = 11 mm).

Because a lens performs an optical Fourier transform at the back focal plane, the focused beam at the back focal plane of an aspheric lens represents the spatial frequency content of the incident beam. The Gaussian envelope of the beam contains only low spatial frequencies and is focused to a small spot on the optical axis, and if the spot size matches the pinhole diameter, then the pinhole only allows this clean gaussian spot; on the other hand, intensity ripples of the incident beam have high spatial frequencies, which are diffracted at larger angles and blocked by the pinhole.

The pinhole diameter (D) is selected by the formula $D=\lambda f_1/r$ where r is the input beam radius at the $1/e^2$ point (~0.5 mm) giving $D \approx 10$ μm.

A plano-convex lens ($f_2$ = 50 mm) is placed after the pinhole, such that the pinhole, located at the front focal plane of this plano-convex lens, provides a collimated beam with a magnification of nearly 4.5× ($f_2/f_1$), giving an output beam with a diameter of ~4.5 mm. We target a 4.5 mm diameter (which can be further increased by increasing the focal length of the plano-convex lens), which is twice the aperture size of the metalens, so that only the central, more uniform part of the Gaussian profile illuminates the metalens and the other part is blocked by the physical aperture.

The collimated Gaussian beam from the spatial filtering system passes through a neutral density filter to control the intensity and then is incident on a 50:50 beam splitter, from which one part of the beam is focused by a metalens that is held on a Thorlabs K5X1 five-axis kinematic mount, which is adjusted manually to align the metalens with the optical axis (X–Y centering, Z, and tip/tilt). The beam is focused by the metalens on a photoresist spin-coated on a Thorlabs glass coverslip(CG15CH), which is placed on a motorized three-axis stage assembly consisting of two Zaber X-LSM025A-SE03 linear stages for X–Y translation and a Zaber X-VSR20A-E01 vertical stage for Z translation and focusing. Most of the focused light is absorbed by the photoresist, and some is reflected, generating a collimated output as it passes through the metalens. This collimated beam then falls on the beam splitter, and one part of the beam is focused onto the CMOS camera by a tube lens.

## S4. Comparison of fabrication performance using the metalens and a conventional objective:

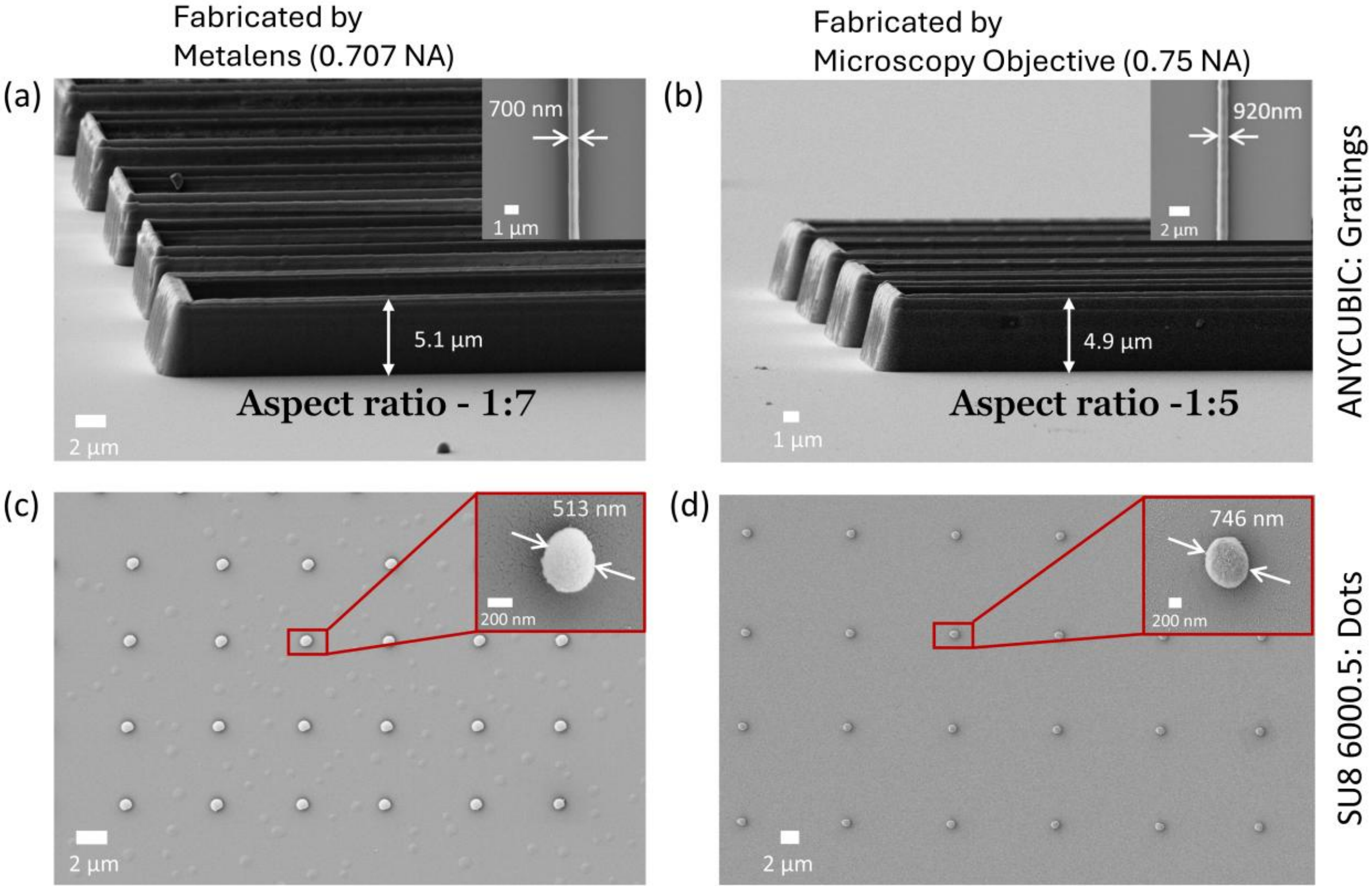

Fig. S4: Structures fabricated by MDLW and conventional DLW under identical conditions. (a,b) High aspect ratio structures in ANYCUBIC photoresist:(a) metalens, linewidth 700 nm and height 5.1 µm (aspect ratio ~1:7); (b) objective, linewidth 920 nm and height 4.9 µm (aspect ratio ~1:5). Insets: top-view SEM images showing the linewidth. (c, d) Dot arrays in SU-8 6000.5: (c) metalens, dot diameter 513 nm; (d) objective, dot diameter 746 nm. Insets: magnified SEM images of a single dot.

To compare the optical and fabrication capabilities of MDLW with those of conventional DLW, we used focal spot characterization (Fig. 2a,b in main text) and also fabricated the equivalent structures using both MDLW (0.707 NA) and a microscopy objective (0.75 NA)-based DLW.. To ensure identical exposure conditions and full-aperture illumination for the microscopy objective, we expanded the beam 4× with a beam expander, which provides a ~18 mm diameter beam that overfills the objective aperture (~5.4 mm). We cut the extra beam diameter by physical aperture and allowed central uniform intensity part to fall on aperture, and kept the same power at focal plane, scan speed, exposure, and photoresist identical for both the MDLW and objective-based systems. First, we analyze the performance of the two systems in terms of their ability to fabricate high aspect ratio structures in ANYCUBIC photoresist; both systems are able to fabricate structures with closely matching heights (~5μm); however, the ability of the metalens to provide tighter lateral confinement allows a smaller linewidth of 700 nm linewidth compared to the conventional DLW linewidth of 920 nm, resulting in a higher aspect ratio of 1:7 compared with conventional DLW of 1:5.

Second, we compared the resolution of the two systems by exposing arrays of dots in SU8 6000.5. Under identical exposure conditions, the smaller focal spot and suppressed sidelobes of the MDLW produce dots with a diameter of 513 nm, compared with 746 nm from conventional DLW, resulting in a 31% reduction in feature size.

## S5 Fabrication of different aspect ratio structures :

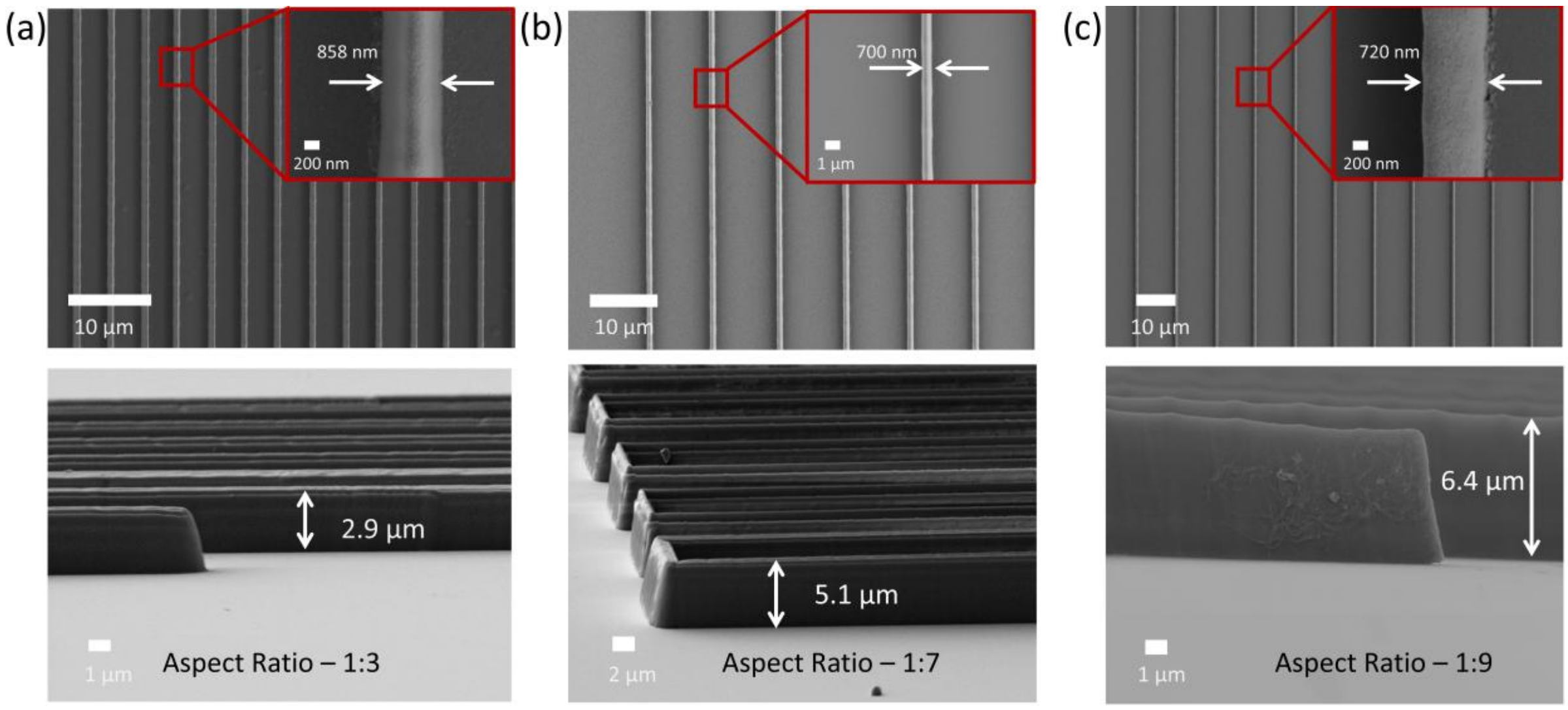

Fig. S5: Fabrication of different aspect ratio structures: (a) aspect ratio of 1:3, (b) aspect ratio of 1:7, and (c) aspect ratio of 1:9.

We used the study shown in Fig. 2f, which illustrates how varying scanning speed and input power can yield different aspect ratios. We fabricated grating structures at a constant input power of 20 μW and different scan speeds of 15 μm/s, 30 μm/s, and 40 μm/s. The linewidth is measured from top-view SEM, and the height is measured from the cross-section view, corrected for the tilt angle, which gives linewidths of 858 nm, 700 nm,720 nm, and heights of 2.9 μm, 5.1 μm, and 6.4 μm, which lead to aspect ratios of 1:3, 1:7, and 1:9, respectively. We attribute this dependence to the light induce self-writing behavior of the photoresist: at lower scan speeds, excess exposure dose broadens the polymerization region, which weakens the self-guiding of light into the resist and limits the structure's height. At the optimum scan speed (40 μm/s at 20 μW), a narrow polymerized channel forms, whose higher refractive index confines the light and drives polymerization deeper into the resist, yielding the tallest and highest aspect ratio structures. At higher scan speeds, the reduced dose leads to incomplete polymerization and a lower aspect ratio.

## S6 Zone design for binary phase flat lens :

Table S1. Radial zone design of the binary-phase flat lens (radius 50 μm, focal length 100 μm, NA ≈ 0.45, λ = 532 nm).

| | | | | | | | | | | | | | | | | | |
|---|---|---|---|---|---|---|---|---|---|---|---|---|---|---|---|---|---|
| **Inner radius (μm)** | 0 | 2 | 4 | 6 | 10 | 14 | 16 | 18 | 22 | 28 | 34 | 38 | 40 | 42 | 44 | 46 | 48 |
| **Outer radius (μm)** | 2 | 4 | 6 | 10 | 14 | 16 | 18 | 22 | 28 | 34 | 38 | 40 | 42 | 44 | 46 | 48 | 50 |
| **Width (μm)** | 2 | 2 | 2 | 4 | 4 | 2 | 2 | 4 | 6 | 6 | 4 | 2 | 2 | 2 | 2 | 2 | 2 |
| **Relative phase delay** | π | 0 | π | 0 | π | 0 | π | 0 | π | 0 | π | 0 | π | 0 | π | 0 | π |

## S7 Quantitative Comparison of MDLW with reported Metalens-based DLW approaches across key DLW Parameters:

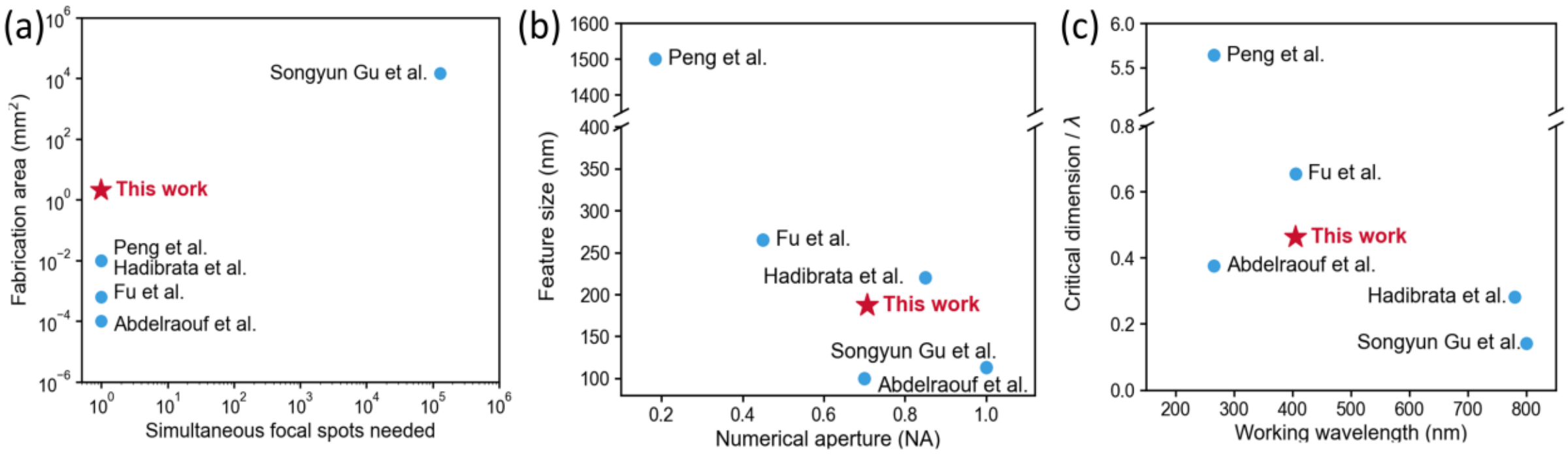

Fig. S7: Quantitative comparison of key DLW parameters of MDLW with reported Metalens DLW approaches. (a)Fabrication area achieved with number of metalens require in system, (b) Minimum feature size achieved with required NA,(c) Critical dimension achieved with working wavelength.

Fig. S7 summarizes the comparison of the proposed MDLW platform with existing DLW approaches. Fig. S7a reveals that MDLW enables fabrication over an area of approximately $2mm^2$ by a single-focus regime, providing a substantially larger fabrication area than previously reported single-metalens-based DLW systems. In terms of minimum feature size,

MDLW employs a 0.707 NA metalens with a hyperbolic phase profile, integrated with a compact laser diode, to achieve a minimum feature size of 185 nm, eliminating the need for complex supercritical-design metalens and sophisticated two-photon polymerization (2PP) to achieve high resolution. While 2PP-based metalens systems provide smaller normalized critical dimension nonlinear thresholding, they require a high-cost, bulky femtosecond laser, whereas MDLW can provide sub-wavelength patterning (C.D.$<0.5\ \lambda$) under a miniaturized, low-cost system.

**S8 Fabrication issues with Metalens integrated in MDLW:** The measured focusing efficiency of the fabricated metalens (~52%) is lower than the simulated value (~65%), mainly because of imperfections introduced during the fabrication process. As shown in Fig. S8, some high-aspect-ratio $TiO_2$ nanopillars collapsed during fabrication and have a tapered geometry rather than an ideal cylindrical shape.

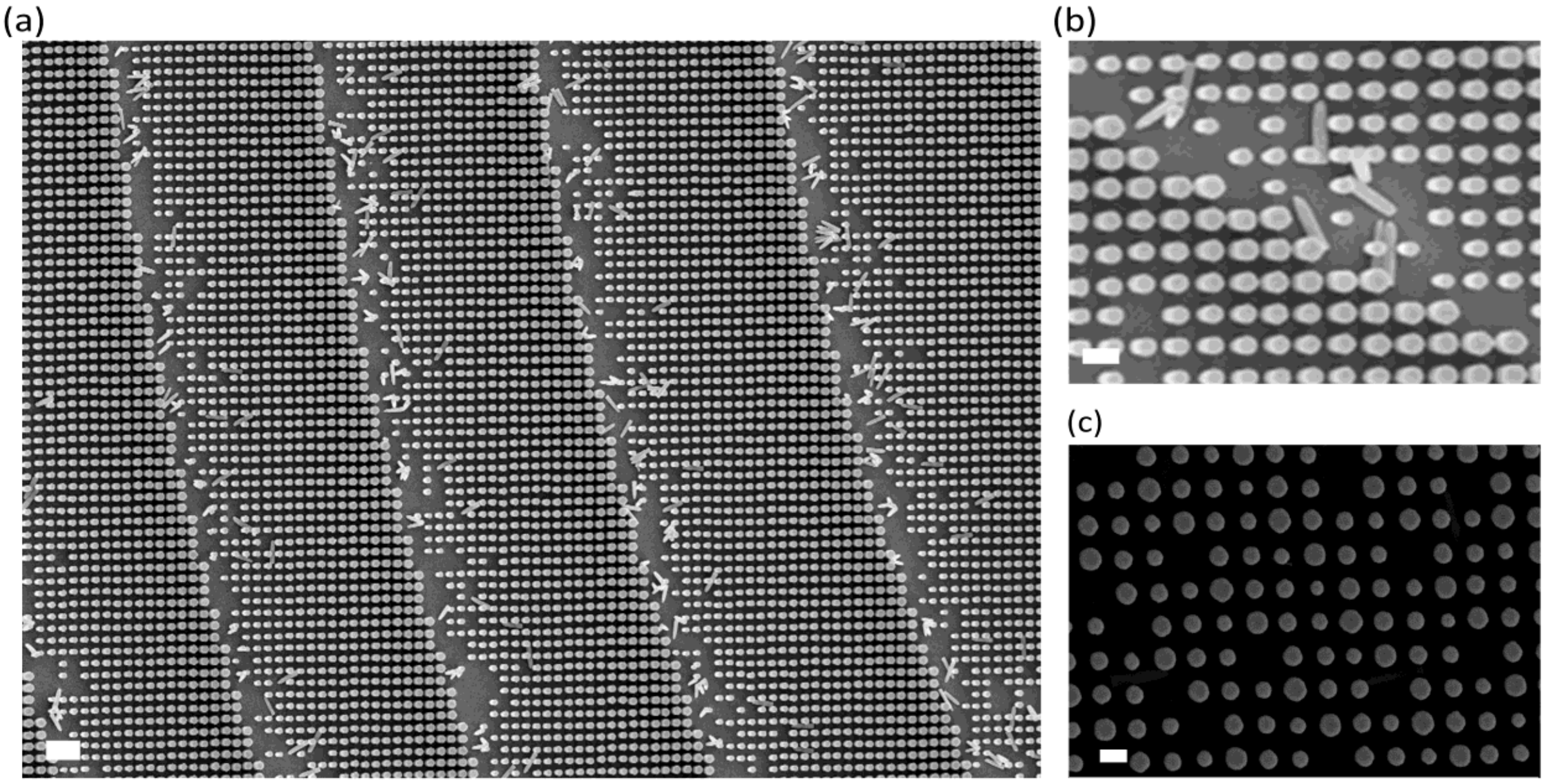

**Fig. S8:** SEM images of fabrication imperfections in the metalens. (a) Large-area view showing collapsed high-aspect-ratio nanopillars, which occur repeatedly along the phase-wrapping zone boundaries of the metalens, where the smallest-diameter (highest-aspect-ratio) pillars are located. (b) Magnified view of the collapsed nanopillars, also showing the tapered geometry of the pillars. (c) Region showing missing nanopillars. Scale bars: (a) 1 μm, (b,c) 200 nm.